\documentclass[twocolumn]{aastex701}

\newcommand{\kms}{km~s$^{-1}$}  
\newcommand{\msun}{$M_{\odot}$}

\begin{document}

\title{SPEC. I.  Spectroscopic PEriod Change of J0651+2844, a Method for LISA Binaries}

\author[orcid=0000-0002-4462-2341]{Warren R.\ Brown}
\affiliation{Center for Astrophysics $\vert$ Harvard \& Smithsonian, 60 Garden St, Cambridge, MA 02138 USA}
\email[show]{wbrown@cfa.harvard.edu}

\author[orcid=0009-0008-1376-0048]{Shantanusinh Parmar}
\affiliation{Department of Astronomy, Cornell University, 122 Sciences Dr, Ithaca, NY 14850 USA}
\email{sp2733@cornell.edu}

\author[orcid=0000-0001-6098-2235,sname='Kilic']{Mukremin Kilic}
\affiliation{Homer L. Dodge Department of Physics and Astronomy, University of Oklahoma, 440 W. Brooks St., Norman, OK, 73019 USA}
\email{kilic@ou.edu}

\begin{abstract}

Galactic double white dwarf binaries are expected to be the most prolific source class for the Laser Interferometer Space Antenna (LISA) gravitational wave observatory.  Unfortunately, most detached white dwarf binaries will appear as constant frequency sources to LISA, and are inclined such that optical eclipse timing is not possible.  Here, we present time-series spectroscopy for the $P=765$~s  double white dwarf binary J0651+2844 obtained over a 15~yr time baseline.  We {measure the} phase of its radial velocity curve at different epochs, {and then perform a global fit to the unbinned radial velocities} to find $\dot{P}=(-9.20 \pm0.06)\times10^{-12}$ s~s$^{-1}$.  {The} 50-fold improvement over previous eclipse timing {comes from the time baseline}.  This result demonstrates that optical spectroscopy can measure frequency change for non-eclipsing LISA white dwarf binaries, the most common multi-messenger laboratory of the future.

\end{abstract}


\section{Introduction} 

The orbits of compact $P<1$~hr binaries containing black holes, neutron stars, and white dwarfs are expected to rapidly shrink due to the emission of gravitational waves.  This is important for the LISA gravitational wave observatory because its design sensitivity peaks at $10^{-3}$~Hz frequencies, or $P\sim10$~min orbital periods \citep{2019CQGra..36j5011R}.  White dwarf binaries are orders-of-magnitude more common than neutron star and black hole binaries, and about 10,000 are expected to be individually resolved by LISA \citep[e.g.][]{korol17, lamberts19, thiele23}.  White dwarfs also emit light, making them guaranteed multi-messenger LISA sources.

Detached white dwarf binaries, with no mass transfer, are arguably the cleanest multi-messenger systems.  {Their gravitational wave orbital decay rate, or chirp rate, depends only on the orbital period and chirp mass of the binaries.}  Yet theory predicts that white dwarfs may tidally heat up as they come into a merger \citep{piro11, benacquista11, dall14, mcneill25}.  Tidal heating has implications for the spin-orbit coupling of the white dwarfs, the stability of their eventual mass transfer, and the final outcome of their merger \citep{fuller12, fuller13, burkart13, scherbak24}.  

For the detached white dwarf binary J0651+2844 discovered by \citet{brown11b}, the prediction is a $\simeq$5\% enhancement to the orbital decay rate due to tidal heating.  Current measurements do not constrain the white dwarf masses accurately enough to test this prediction \citep{hermes12c}.  

{LISA will directly measure J0651+2844's gravitational wave strain amplitude, a quantity that depends on the binary's chirp mass and distance.  LISA will not directly measure J0651+2844's orbital frequency change, because in 4~yr it is smaller than a single LISA frequency bin \citep{2019CQGra..36j5011R}.  This is true for all $f<3$~mHz white dwarf binaries \citep{amaro23}.  LISA will, however, measure gravitational wave phase with a precision inversely proportional to signal-to-noise ratio \citep{seto23}.  For J0651+2844, \citet{seto23} forecast a 10\% orbital decay constraint from LISA gravitational wave phase measurements.}   Importantly, optical measurements of orbital period change, distance, sky location, and binary inclination can be used {as joint constraints} to greatly improve the gravitational wave parameter solution and mass constraint \citep{shah13, shah14, barrientos25}.

In this paper, we present an observational approach to measure period change, $\dot{P}$, using optical spectroscopy.  We fit time-series radial velocity measurements to determine the phase of the radial velocity orbit and the time of spectroscopic conjunction at different epochs.  This approach works equally well on eclipsing and non-eclipsing binaries.

We choose J0651+2844 as our test case because it has an existing $\dot{P}$ from eclipse timing \citep{hermes12c}.  The detached white dwarf binaries J1539+5027 and J2243+5242, with orbital periods of 415~s and 528~s, also have $\dot{P}$ measured from eclipse timing \citep{burdge19, burdge20}.  What makes J0651+2844 unique is that we have a 15 year time baseline of radial velocities, and an opportunity to improve its published $\dot{P}$ uncertainty by an order of magnitude.

J0651+2844 is a single-lined spectroscopic binary dominated by a hydrogen atmosphere DA white dwarf \citep{brown11b}.  Stellar atmosphere model fits to the spectra determine it is a 0.26~\msun\ He-core white dwarf.  The observed velocity amplitude and inclination determine that the unseen companion is a 0.50~\msun\ CO-core white dwarf \citep{hermes12c}.  The gravitational wave merger timescale of these two white dwarfs is 1 million years.  Here, we show that optical spectroscopy can provide a $\dot{P}$ measurement with 1\% or better precision.

\section{Observations}

We have acquired nine epochs of time-series spectroscopy of J0651+2844 since its discovery in 2011. Few of the spectroscopic data sets were obtained with timing in mind, however.  Spectra were acquired using different spectrograph set-ups, covering different parts of the optical spectrum.  Table~\ref{tab:summary} summarizes the observations.  The 553 radial velocity measurements are provided in the Appendix.

\subsection{Spectroscopy}

The goal of the early epochs of spectroscopy was to characterize J0651+2844's radial velocity curve.  Different spectrograph set-ups were used to try to minimize the impact of phase smearing in this faint and rapidly varying object.  Epochs 1, 6, and 7 were acquired with the MMT Blue Channel Spectrograph \citep{schmidt89} using the 832 line mm$^{-1}$ grating in 2nd order and the 1.25 arcsec slit, covering 3600--4500 \AA\ at 1.2 \AA\ spectral resolution.  Epochs 2 and 3 were acquired with the MMT Blue Channel Spectrograph using the 800 line mm$^{-1}$ grating and the 1.0 arcsec slit, covering 3550--5500 \AA\ at 2.3 \AA\ spectral resolution.  Later, epochs 8 and 9 were acquired with the MMT Blue Channel Spectrograph using the 500 line mm$^{-1}$ grating and the 1.25 arcsec slit, covering 3800--6900 \AA\ at 4.7 \AA\ spectral resolution.  

Epoch 4 was acquired with the Keck Low Resolution Imaging Spectrograph \citep{oke95} on UT 2013 Feb 8 using the 600 line mm$^{-1}$ blue grism and the 600 line mm$^{-1}$ red grating with a 1.0 arcsec slit. Here, we ignore the red grating data since it only includes H$\alpha$. The blue grism data covers 3200--5600 \AA\ at 4.0 \AA\ spectral resolution.  The goal of this data was to measure the Rossiter McLaughlin effect.  To minimize observing overheads, we spatially offset the target down the slit in a series of 30\,s sub-exposures, reading out the detector after the seventh sub-exposure.

Epoch 5 was acquired with the MMT Binospec Spectrograph \citep{fabricant19} using the 1000 line mm$^{-1}$ grating and the 1.0 arcsec slit, covering 3750--5150 \AA\ at 1.2 \AA\ spectral resolution.  The goal of this data was a spectrograph commissioning test.

We acquired all spectra in sets of back-to-back exposures, with a comparison lamp exposure at the end for accurate wavelength calibration.  We typically obtained $\sim$30 spectra per epoch, and in many cases acquired time-series on two different nights of an observing run (Table~\ref{tab:summary}).

\subsection{Radial Velocities}

We measure radial velocities by cross-correlating individual spectra with a common template using the RVSAO package \citep{kurtz98}.  The median statistical error of our measurements is $\pm$40 \kms, or 3\% of J0651+2844's radial velocity amplitude. 

Short back-to-back exposures of bright standard stars suggest that uneven spectrograph slit illumination can further introduce a systematic $\pm$10 \kms\ velocity error into the measurements.  Our exposure times ranged from 25\,s to 150\,s.  Yet these short exposures are relatively long compared to J0651+2844's orbital period, which means the exposures integrate over a finite portion of the radial velocity curve.  Since the radial velocity curve is well-defined, we correct phase smearing analytically.\footnote{Exposing over a finite portion of the phase curve reduces the observed velocity amplitude by a factor of $\sin{x}/x$, where $x=\pi~{\rm (exptime)}/P$; exposure time and $P$ are in seconds.}

Another source of systematic error is spectrograph flexure during the course of time-series observations.  We measure and remove this systematic using the radial velocities of night sky lines, which are at rest.  {Our approach is to cross-correlate the night sky spectrum measured along the slit.  The Hg 4358.34~\AA\ line, from mercury streetlamps in Tucson and Nogales, is the strongest sky line in the bluest MMT set-ups.}

A final systematic comes from the nightly flux calibration and the different spectral ranges used for cross-correlation, which can result in $\simeq$10 \kms\ systematic shifts in the measured velocity between spectrograph set-ups.  We conclude that the different epochs have velocity zero points accurate at the $\pm$10 \kms\ level.

\begin{deluxetable}{cccccc}
 \tablecolumns{5} \tablewidth{0pt}
 \tablecaption{Spectroscopic Observations and Timing\label{tab:summary}}
 \tablehead{
    \colhead{Epoch} & \colhead{$n_{\rm obs}$} & \colhead{$t_{\rm span}$} & \colhead{$T_{\rm 0~BJD-TDB}$} & \colhead{$\sigma T_{\rm 0}$} & \colhead{$O-C$} \\
     &   & (d) & (d) & (s) & (s)}
        \startdata
1 - 2011 &  27 & 0.92 & 2455622.7647685   & 1.98 & 0          \\
2 - 2011 &  54 & 4.03 & 2455862.9457153   & 1.69 & $-3.35$    \\
3 - 2012 &  25 & 0.03 & 2456039.6428270   & 3.08 & $-9.30$    \\
4 - 2013 & 312 & 0.22 & 2456331.7229504   & 0.89 & \nodata    \\
5 - 2017 &  33 & 0.99 & 2458071.0064755   & 3.80 & $-266.11$  \\
6 - 2020 &  30 & 0.06 & 2459199.9040296   & 3.31 & $-573.73$  \\
7 - 2023 &  26 & 1.02 & 2460288.7865294   & 3.56 & $-978.72$  \\
8 - 2025 &  16 & 0.04 & 2460732.7015687   & 6.87 & $-1168.57$ \\
9 - 2025 &  30 & 1.96 & 2460974.0059951   & 2.08 & $-1284.52$ \\
        \enddata
        \tablecomments{ $O-C$ computed for $P=765.2048861$~s at $T_{\rm ref}$.}
 \end{deluxetable}

\subsection{Times} \label{sec:times}

All spectroscopic observations recorded the open shutter time, typically with the DATE-OBS and UTC keywords in the FITS file headers.  For our analysis, we add half the exposure time to the open shutter time, and convert the mid time of each exposure to Barycentric Julian Date in the Barycentric Dynamical Time standard \citep[BJD-TDB,][]{eastman10}.

We believe our timing is precise to better than 1~s. The MMT Blue Channel spectrograph control computer uses network time protocol and maintains a local time that should be precise at the millisecond level. The exact moment when the shutter opens at the target's location on the slit is less well defined, however.  Telescope staff believe the shutter time is precise at the 0.1~s level.

Three epochs of observations suffer from systematic timing error that we must address.  Epoch~1 Blue Channel observations only recorded the time of the exposure command, in integer seconds.  We analyze the Blue Channel data archive and find a mean $4.2\pm0.8$~s delay between the exposure command and the open shutter time.  We correct epoch~1 BJD-TDB times by this value.

Epoch~5 Binospec commissioning observations also recorded the time of the exposure command.  We analyze the Binospec data archive and find a mean $9.1\pm0.3$~s delay between the time of the exposure command and the open shutter time.  We correct epoch~5 BJD-TDB times by this value.

Epoch~4 observations are problematic.  The start and end times of each Keck observation are recorded with 0.01~s precision, however it is unclear when the sub-exposures occurred.  After each sub-exposure the shutter was closed, the telescope was offset 10 arcsec, the guide star was re-acquired, and then the next sub-exposure was begun.  The total elapsed times vary from 47~s to 63~s more than the combined sub-exposure times, suggesting that guide star acquisition was a variable process.  Indeed, assuming that the sub-exposures are evenly spaced results in a noisy radial velocity curve inconsistent with the velocity errors.  A handful of sub-exposures have twice the usual signal-to-noise, indicating that the spatial offset failed in those cases.  Turning the problem around, we can use J0651+2844's well-defined radial velocity curve to estimate the time of the sub-exposures in each 7 exposure sequence.  This approach results in a radial velocity curve in better agreement with the velocity errors, but only addresses the relative timing of sub-exposures.  We do not know, systematically, when the first sub-exposure in each sequence actually began.  The times in Table~\ref{tab:data} assume the first sub-exposure begins at UTC.  We confront this issue in the Analysis and Results section.

In the end, the effective precision of our BJD-TDB times is dominated by our radial velocity uncertainties, not the recorded open shutter times.  The median $\pm40$ \kms\ uncertainty, given the well-defined velocity curve, corresponds to a $\pm8$~s uncertainty in time for a single measurement.  Timing accuracy is more important for tying the epochs together and measuring $\dot{P}$.

\begin{figure*}
\centering
\includegraphics[width=0.7\linewidth]{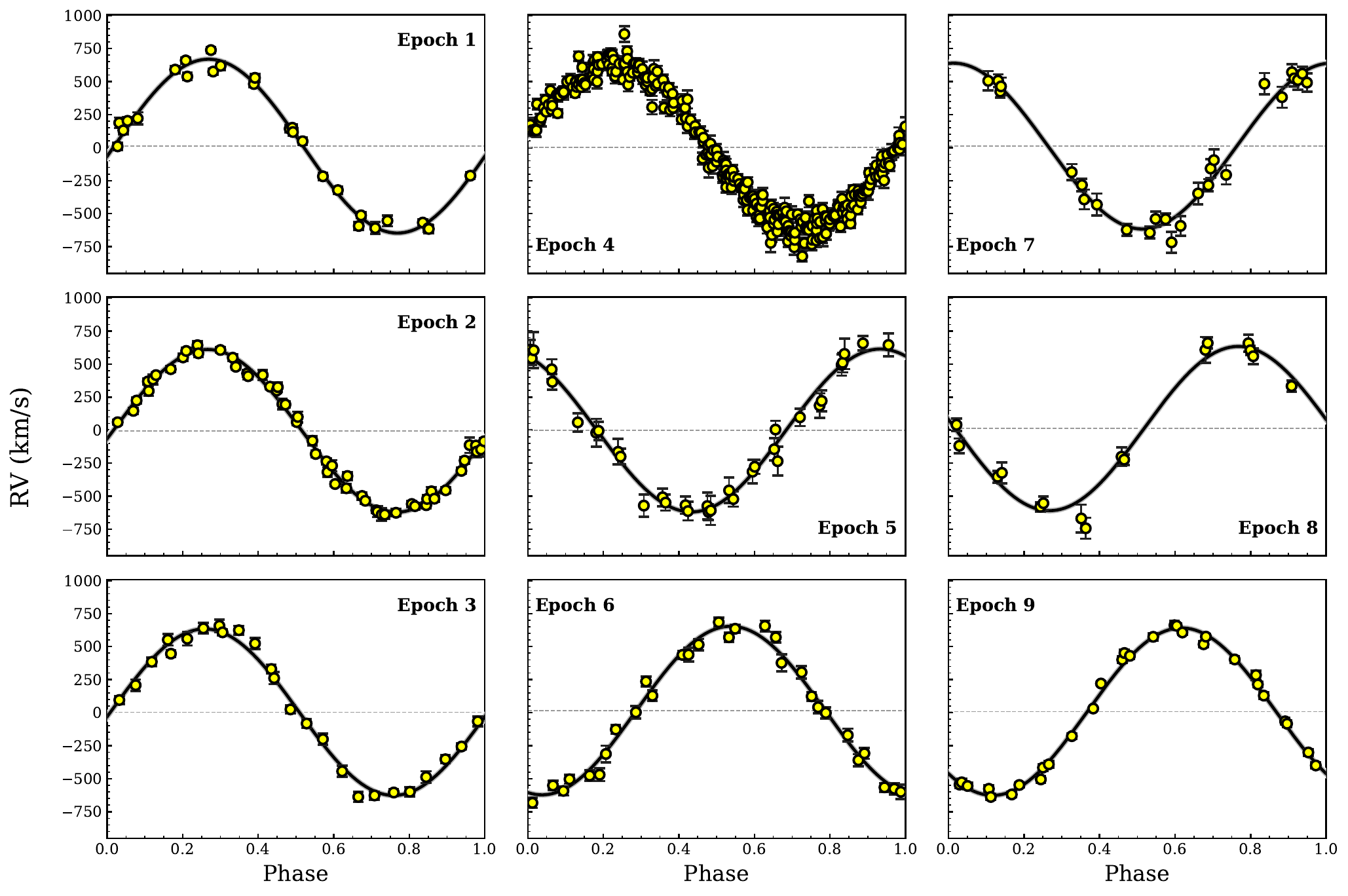}
\caption{Radial velocity measurements (yellow dots) and our model fits (black lines) plotted by epoch.  We draw phase with respect to epoch 1.  The drift in phase is the effect of $\dot{P}$.
\label{fig:RVFit}}
\end{figure*}

\section{Analysis and Results}

We begin our analysis by fitting the radial velocities by epoch, and investigating the $\chi^2$ distribution of the $P$ and $\dot{P}$ fit.  We then consider a global fit to the radial velocity data using a Bayesian approach. 

\subsection{Radial Velocity Orbit Model}

We measure the phase of J0651+2844's orbit by fitting a model to the individual radial velocity measurements.  There is no evidence for eccentricity and so we adopt a circular orbit model for the radial velocity data
\begin{equation}
    RV_i = K \sin\!\left(\frac{2\pi (t_i - T_0)}{P}\right) + \gamma,
    \label{rv_model}
\end{equation} where $RV_i$ is the radial velocity measurement, $K$ is the semi-amplitude, $P$ is the orbital period, $T_0$ is the time of spectroscopic conjunction (when $RV=\gamma$ and increasing), and $\gamma$ is the systemic velocity.  Our approach is to fit the measurements by epoch.

We solve for the best fitting orbital parameters by minimizing $\chi^2$.  The epochs have well-defined $\chi^2$ minima, and so we use a $\Delta \chi^2$ approach to estimate confidence limits \citep{press92}.  

Figure \ref{fig:RVFit} shows our orbital fits to each epoch, with the measurements phase-folded on $P$.  The visible shift in phase with respect to epoch 1 is the effect of $\dot{P}$, which we fit below.

Physically, we expect $K$ and $\gamma$ to remain constant across epochs.  To make a self-consistent comparison across epochs, we fix $P$ and estimate radial velocity parameter uncertainties from bootstrap re-sampling.  We find that the semi-amplitudes of the 9 epochs are statistically consistent, to within their uncertainties, across all epochs.  The weighted mean is $K=625.9\pm3.9$ \kms.

The systemic velocities span a range 5 times larger than their typical $\pm$12 \kms\ uncertainty, however, suggesting there are velocity zero point offsets between different telescope and spectrograph set-ups as expected.  Epoch~4 is the greatest outlier but also the most suspect, given the unusual way we acquired those spectra.  The good news is that $\gamma$ is irrelevant to the $\dot{P}$ measurement so long as we fit the data by epoch.  The weighted mean, excluding epoch 4, is $\gamma=19.0\pm3.4$ \kms.  Note that we do not correct $\gamma$ for the 4.5 \kms\ gravitational redshift of the 0.26 \msun\ white dwarf.

\subsection{Time of Spectroscopic Conjunction}

The parameter of primary interest is $T_0$, the time of spectroscopic conjunction.  Our approach is to adopt a trial $P$ and jointly fit $K$, $\gamma$, and $T_0$ for each epoch, so that $K$ and $\gamma$ can absorb epoch- and instrument-dependent velocity offsets.

We use bootstrap re-sampling with replacement to quantify the uncertainty in $T_0$.  To keep the bootstrap fits well-conditioned, $K$ is required to be positive and $\gamma$ is required to be within $\pm K$ of the global best-fit value.  Depending on the draws, bootstrap re-sampling can sometimes cause the $T_0$'s to jump by integer values of $P$. We thus check for $T_0$'s offset by integer values of $P$, and phase wrap them back to the original (un-resampled) $T_0$ range before computing the standard deviation.
Table~\ref{tab:summary} presents our best-fit $T_0$ and the uncertainties for each epoch.

\begin{figure*}        
\includegraphics[width=0.9\linewidth]{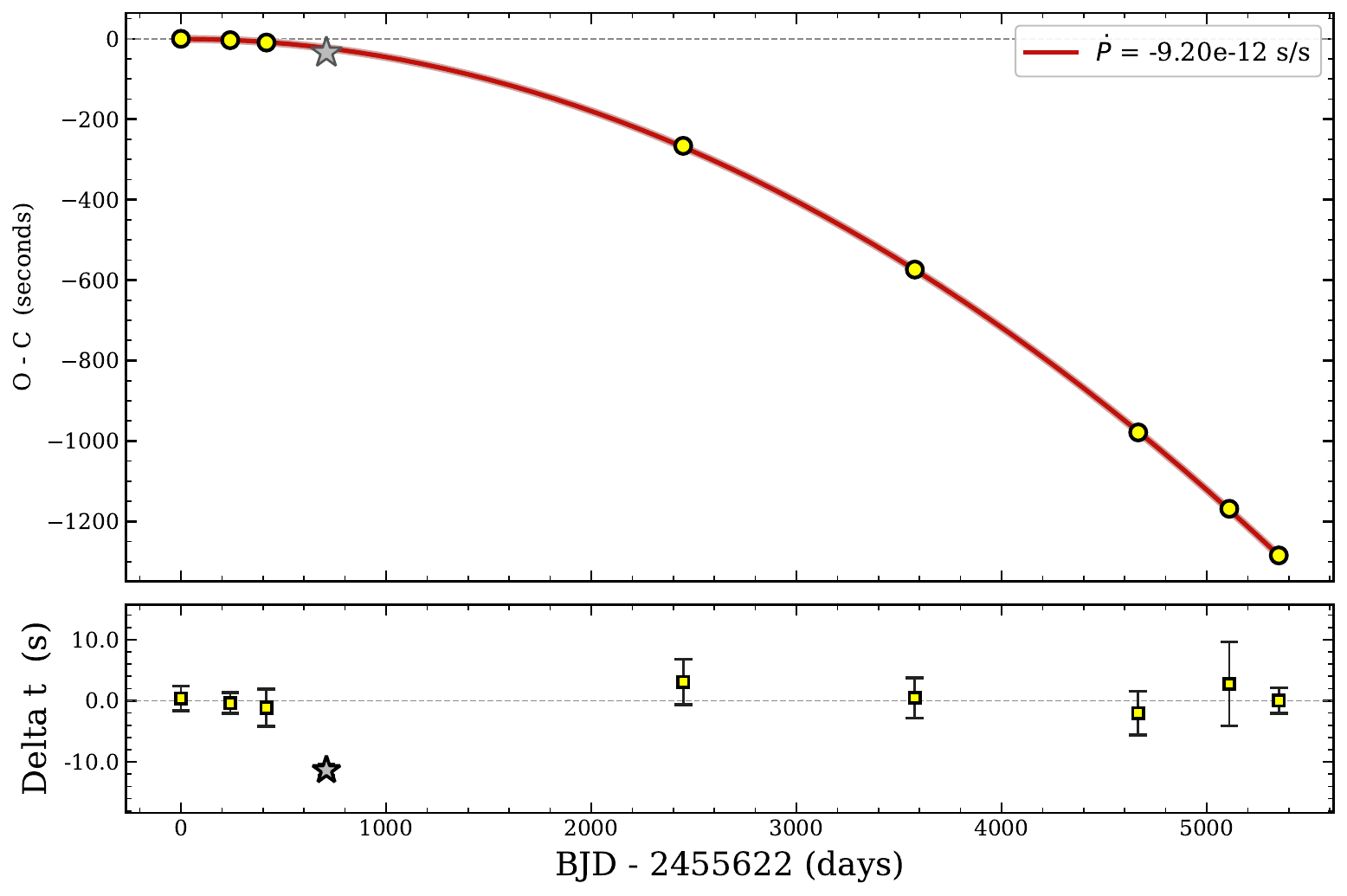}
\centering
\caption{Observed minus computed time of spectroscopic conjunction (yellow dots) over a 15 year baseline.  Bottom panel plots residuals to the best fit (red line).  Epoch 4 (gray star) is plotted for reference only, it was not used in the final $\dot P$ calculation.
\label{fig:OCcurve}}
\end{figure*}

\subsection{Orbital Period Change}

The goal of our analysis is to determine $\dot P$.  Given the $T_0$ values for each epoch, we calculate the observed minus computed $O-C$ times at a fixed period.  The $O-C$ values track the difference between the observed $T_0$'s and the values predicted for a constant $P$.  If $P$ is shrinking, the observed $T_0$ will shift forward in time every orbit, and the $O-C$ values will become increasingly negative over time.  For a constant $\dot P$, the effect grows as $t^2$.  

We thus fit the measurements with a weighted least-squares quadratic, $O–C = a + c \cdot t^2$ (Figure~\ref{fig:OCcurve}).   The relation between $\dot{P}$ and the quadratic coefficient is $\dot{P} = 2 c P$, where $\dot{P}$ has a dimensionless unit of s~$s^{-1}$.  For J0651+2844, the $O-C$ value exceeds $P$ after about 4000 days (or about 450,000 orbits), thus we are careful to check for phase wraps when computing $O-C$.  We determine the best-fitting values of $P$ and $\dot{P}$ from the global minimum in $\chi^2$.

The precision of the fit comes from the 15 yr time baseline.  The final epochs provide the greatest leverage because $O-C$ grows as $t^2$.  Epoch 8 is unfortunately a noisy set of 16 spectra taken over 1 hr, and is the statistically weakest point.  Epoch 4, which has 312 spectra taken over a half-night at Keck, is the most precise $O-C$ point.

We perform an ablation study on epoch 4 to address our concern about systematic error.  The epoch 4 spectra have a significant offset in $\gamma$ as well as a $\simeq10$~s offset in $T_0$ relative to the 8 MMT epochs (Figure~\ref{fig:OCcurve}).  Removing epoch 4 changes the $\dot{P}$ solution by $>2\sigma$, which means epoch 4 is systematically pulling the fit.  We choose to exclude epoch 4 to avoid any possible systematic error in the final solution.

We apply our methodology to the 8 epochs of MMT spectroscopy and obtain the final result $\dot{P} = (-9.20 \pm 0.15) \times 10^{-12}$ s~s$^{-1}$.  Figure~\ref{fig:OCcurve} plots our fit to the $O-C$ times.

{We adopt our reference epoch $T_{\rm ref}$ to be the time of spectroscopic conjunction at $t_{\rm mid}$, the error-weighted mean time of the data, 
\[T_{\rm ref}=2457753.375617\pm0.000020\;\rm d.\]
The best-fit period is $P=765.2048861 \pm 0.0000087$~s at $T_{\rm ref}$.  To calculate J0651+2844's period at another time $t$, $P(t) = P + (t - T_{\rm ref}) \dot{P}$.}

This whole approach, deriving $\dot{P}$ from an $O–C$ diagram built from radial-velocity timing, mirrors the eclipse-timing method used in the original J0651+2844 gravitational-wave decay measurement \citep{hermes12c}, just adapted to spectroscopic conjunction times instead of photometric eclipses.

\begin{figure}    
\includegraphics[width=\linewidth]{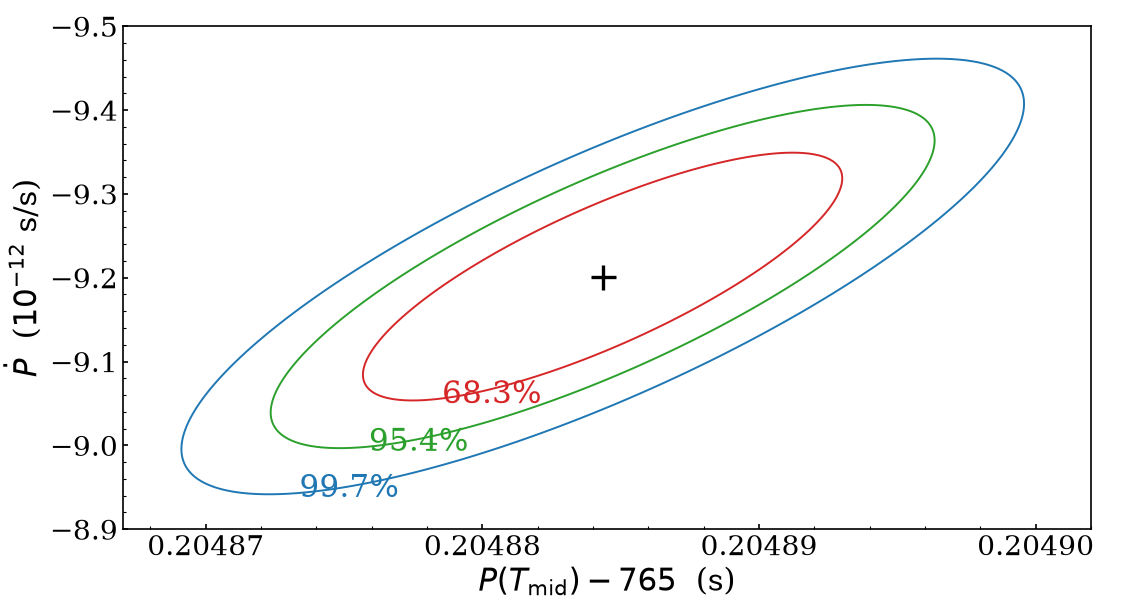}
\caption{Co-variance of $P$ and $\dot P$.  Confidence levels are contours of $\Delta \chi^2$ appropriate for a 5 parameter fit.
\label{fig:Corr}}
\end{figure}

\subsection{Joint Uncertainties}

Because the $O-C$ values depend on both $P$ and $\dot{P}$, we estimate the joint uncertainties of $P$ and $\dot{P}$ from the global $\chi^2$ minimum in the $(P,\dot{P})$ plane.  We take a grid of fixed $(P,\dot{P})$ values and compute
  \begin{equation} \chi^2(P,\dot{P}) = \min_{\phi} \sum_i \left[ \frac{v_i - v_{\rm model}(t_i;\,P,\dot{P},K,\gamma,\phi)}{\sigma_i} \right]^2 , \end{equation}
where $v_{\rm mod}$ incorporates the quadratic phase evolution induced by a nonzero $\dot{P}$.  The global best-fit point $(P_{\rm best},\dot{P}_{\rm best})$ was obtained by minimizing this $\chi^2(P,\dot{P})$ surface with a Nelder--Mead simplex search over $P$ and $\log_{10}|\dot{P}|$.  

Figure~\ref{fig:Corr} plots the result of this analysis.  Because we fit the spectroscopic measurements with 5 parameters, we draw contours at $\Delta\chi^2$ = 5.89, 11.3, and 18.2 corresponding to the $68.3\%$, $95.4\%$, and $99.7\%$ confidence levels for 5 degrees of freedom \citep{press92}.  {We report $P$ and $\dot{P}$ errors from the 68.3\% confidence level in Figure~\ref{fig:Corr}.}

\begin{deluxetable}{ccc}
\tablecolumns{3}
\tablewidth{0pt}
 \tablecaption{Best-fit Parameters\label{tab:corrsummary}}
 \tablehead{
   \colhead{Parameter} & \colhead{Fit to Epochs} & \colhead{Global Bayesian}
 }
\startdata
$K$       & $625.9\pm3.9$ \kms                           & $630.7 \pm 3.0$ \kms \\
$\gamma$  & $19.0\pm3.4$  \kms                           & $4.4\pm2.1$ \kms \\
$P$       & $765.2048861 \pm 0.0000087$ s                & $765.2048862 \pm 0.0000036$ s \\
$\dot{P}$ & $(-9.20 \pm 0.15)\times10^{-12}$ s\,s$^{-1}$ & $(-9.20 \pm 0.06)\times10^{-12}$ s\,s$^{-1}$ \\
\enddata
 \tablecomments{ $P$ reported at reference epoch BJD-TBD 2457753.375617 d.}
\end{deluxetable}

\begin{figure*}
\centering
\includegraphics[ height=350px]{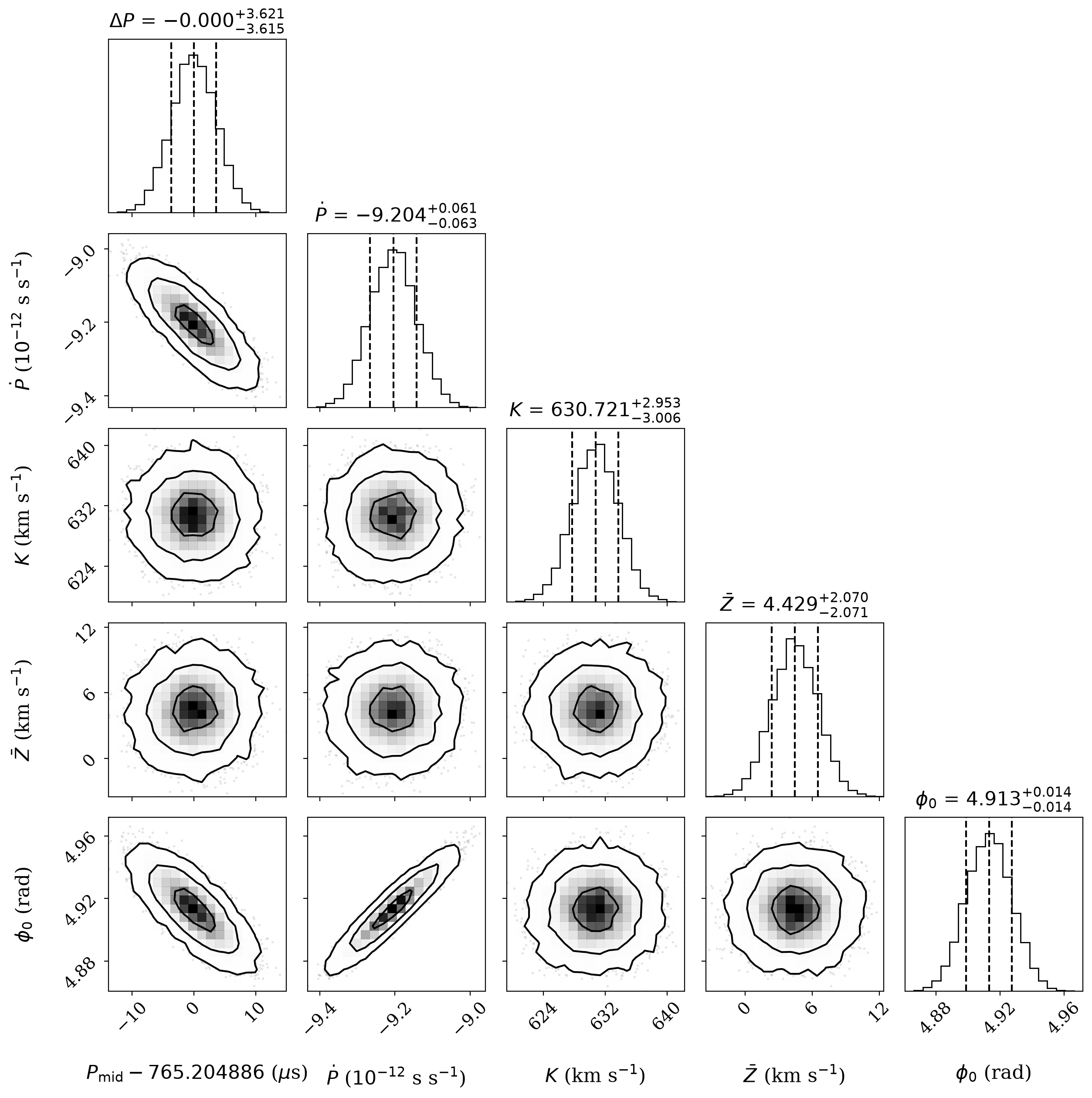}
\caption{Corner plot for the Bayesian 5 parameter fit.
\label{fig:prob}}
\end{figure*}

\subsection{Bayesian Analysis}  \label{sec:bayes}

We double-check our fit to the individual epochs with a global Bayesian fit to the radial velocity data excluding epoch 4.  We adopt a model in which the orbital decay enters the orbital phase directly, rather than being fit afterwards from epoch $O-C$ times.  The predicted velocity at time $t$ is
\begin{equation}
  v(t) = \gamma + K \sin\!\left[ 2\pi N(t) + \phi_0 \right]
  \end{equation}
\begin{equation}
  N(t) = \frac{\tau}{P} - \frac{\dot{P}}{2}\frac{\tau^{2}}{P^{2}}, \qquad
  \tau = t - T_{\rm ref},
  \label{eq:bayes_model}
\end{equation}
where $N(t)$ is the number of orbital cycles elapsed since the reference epoch $T_{\rm ref}$, a choice that helps reduce the correlation between $P$ and $\dot{P}$.  This model has five free parameters: the orbital period $P$ at $T_{\rm ref}$, its derivative $\dot{P}$, the velocity semi-amplitude $K$, the systemic velocity $\gamma$, and the phase $\phi_0$. $K$ and $\gamma$ are shared by all epochs. We adopt a Gaussian likelihood, $\ln\mathcal{L} = -\chi^{2}/2$, using the quoted measurement uncertainties.

We sampled the posterior with the affine-invariant ensemble Markov Chain Monte Carlo sampler using 32 walkers initialized around the least-squares solution and run for 15,000 steps each. We discarded the first 3,000 steps as burn-in and thinned the remainder by half the integrated autocorrelation time, confirming that the chains exceeded 50 autocorrelation times.  

The results are summarized in Table~\ref{tab:corrsummary}.  We report the posterior median of each parameter with uncertainties from the 1 $\sigma$ percentiles of its marginal distribution, and quote $P$ at the $T_{\rm ref}$ reference epoch.

The Bayesian approach affirms that the radial velocity parameters, while critical to modeling the data, are not strongly correlated with $N(t)$.  The global $K$ is consistent with the weighted mean $K$ of the individual epochs, but inflated because of the velocity offsets between epochs.  The weighted mean $K$ of the individual epochs is more accurate.  The global $\gamma$ differs from the weighted mean $\gamma$ of the individual epochs because of the different weightings involved.  

{We try a Bayesian fit with epoch-dependent systemic velocities and find the same answer as above.  The epoch $\gamma$'s are within 3-$\sigma$ of the global value and are weakly correlated $|\rho|<0.04$ with $\dot{P}$.  Phase is not sensitive to the velocity zero-points.  Adding more parameters reduces the best-fit $\chi^2$ by 13.4 but increases the Bayesian information criterion by 38.4, and so the Bayesian information criterion prefers a single $\gamma$ (Equation 3).

Importantly, all approaches to fitting the radial velocity data} find statistically identical $P$ and $\dot{P}$ solutions (Table~\ref{tab:corrsummary}).

\section{Discussion}

Radial velocities provide us with a new way to measure $\dot{P}$ that works for eclipsing and non-eclipsing binaries alike.  One advantage of our approach is its mathematical simplicity compared to light curve modeling. \cite{hermes12c}, for example, measure $\dot P$ from a Fourier series fit to the light curve data.  Our $\dot P$ result is statistically consistent with the eclipse timing value and about 50 times more precise, thanks to the extended time baseline of our observations.  {Our final solution comes from a global fit to all the radial velocities.}

Interestingly, the observed $\dot{P}$ may not be entirely due to gravitational wave radiation.  In detached white dwarf binaries, tidal dissipation can transfer orbital energy into stellar spin-up as the components synchronize \citep{scherbak24}.  Since tidal dissipation scales more steeply with orbital period than does gravitational wave radiation, this contribution can add to the gravitational wave-driven decay. 

In J0651+2844, the observed ellipsoidal variation shows that the white dwarf is tidally distorted \citep{brown11b}.  \citet{piro11} quantify the likely effect on $\dot P$ using a tidal quality factor approach, and estimate a 5\% increase from tidal heating over the pure General Relativity $\dot P$ value.  To distinguish this prediction from General Relativity requires a more accurate binary mass measurement than is possible with current optical data.  {Combining our $\dot{P}$ with other optical and future gravitational wave measurements promises to constrain the binary mass and tidal heating in J0651+2844.}

While this study is framed around Galactic binary gravitational wave science, the conceptual value extends beyond LISA sources.  The same radial velocity-decomposition logic extends naturally to exoplanet science, by shifting the focus from period decay to orbital eccentricity evolution. This is relevant to hot-Jupiter tidal-decay studies: the leading test case, WASP-12b, shows a period decrease of $-29 \pm 3$~ms~yr$^{-1}$, corresponding to an in-spiral timescale of 3.2~Myr \citep{2025PSJ.....6..300W}. 

\subsection{Future Work}

Our experience with J0651+2844 provides some guidance on how to optimize future observations.  Higher signal-to-noise spectra provide better orbital phase constraints.  Thus it is a good idea to use exposure times that are a modest fraction of $P$.  Velocity smearing does not degrade the orbital phase measurement.  It is also better to acquire time-series spectra on multiple nights of an observing run.  A longer time baseline in an epoch provides a stronger period constraint.  Obtaining observations with the same spectrograph set-up would eliminate problems with the systematic radial velocity offsets seen in different set-ups.  

In the future, we intend to apply our methodology to known LISA binaries that do not have $\dot{P}$ measurements.  Radial velocity timing is less precise and observationally more expensive than eclipse timing, however.  Thus it makes sense to prioritize non-eclipsing binaries that are expected to have large $O-C$ times and high signal-to-noise LISA detections.  We are currently collecting follow-up spectra for a dozen of the most interesting ELM Survey binaries, and the next target is clear.

J0935+4411 is a $P=20$~min binary discovered by \citet{kilic14} that has the largest expected strain amplitude among the known LISA verification binaries \citep{kupfer24}.  J0935+4411 has no detected light curve variability.  But its spectroscopic $O-C$ exceeds 3~min at the time of this writing.  Every additional epoch of spectroscopy significantly improves its $\dot{P}$ measurement.  

\section{Conclusion}

We present 15 years of optical time-series spectroscopy for the double white dwarf binary J0651+2844.  We pay careful attention to the accuracy of the radial velocity measurements and the open shutter times.  We fit the radial velocities with a circular orbit model, measure the time of spectroscopic conjunction by epoch, and compute $P$ and $\dot{P}$ by minimizing $\chi^2$.  We obtain a statistically identical result from a global Bayesian fit to the data, {which we adopt as our final value.}

We find that J0651+2844 has $\dot{P}=(-9.20 \pm0.06)\times10^{-12}$ s~s$^{-1}$.  {We are able to make a 1\% measurement because of} the time baseline:  the orbital phase of J0651+2844 has shifted by well over 20 min, about twice its orbital period, since its discovery in 2011.  The most accurate semi-amplitude is the weighted average of the individual epochs, $K=625.9\pm3.9$~\kms.

The take-away is that we can use optical spectroscopy {acquired over decade time baselines} to measure $\dot{P}$ for all non-eclipsing LISA white dwarf binaries.  We are collecting observations for ELM Survey binaries now.

\begin{acknowledgments}

We thank Dr.\ A.\ Gianninas for his valuable help with the Keck LRIS spectra.  {We thank the referee and M.\ Barrientos for comments that improved this paper.}

This work was supported in part by the Smithsonian Institution, the NSF under grant  AST-2508429, and NASA under grants 80NSSC24K0380 and 80NSSC24K0436.

Observations reported here were obtained at the MMT Observatory, a joint facility of the Smithsonian Institution and the University of Arizona.

Some of the data presented herein were obtained at Keck Observatory, which is a private 501(c)3 non-profit organization operated as a scientific partnership among the California Institute of Technology, the University of California, and the National Aeronautics and Space Administration.  The Observatory was made possible by the generous financial support of the W.\ M.\ Keck Foundation. 

Keck telescope time was granted by NOAO proposal 2013A-0084 through the Telescope System Instrumentation Program funded by NSF.

\end{acknowledgments}

\facilities{MMT (Blue Channel spectrograph), MMT (Binospec spectrograph), Keck:I (LRIS spectrograph)}

\software{RVSAO \citep{kurtz98}}

\clearpage
\appendix
\section{Radial Velocity Data}
Table \ref{tab:data} presents the 553 radial velocity measurements.  The columns are the epoch of observation, the Barycentric Julian Date at the mid exposure time, the barycentric radial velocity, the radial velocity error, and the exposure time.  {The radial velocities include all instrumental calibrations, including the wavelength calibration correction measured from night sky lines, but we do not re-scale the velocities for phase smearing given the exposure times.}

\begin{deluxetable}{ccccc}
 \tablecolumns{5} \tablewidth{0pt} \tabletypesize{\scriptsize}
 \tablecaption{Radial Velocity Data\label{tab:data}}
 \tablehead{
    \colhead{Epoch} & \colhead{BJD-TDB} & \colhead {RV} & \colhead{Error} & \colhead{Exptime} \\
     & (d) & (km s$^{-1}$) & (km s$^{-1}$) & (s)}
        \startdata
            1 & 2455622.76807033 &  508.56 & 30.06 & 150 \\
            1 & 2455622.77001456 & -288.88 & 28.46 & 150 \\
            1 & 2455622.77200519 & -519.54 & 26.26 & 150 \\
            1 & 2455622.77393782 &  202.98 & 27.93 & 150 \\
            1 & 2455622.77589365 &  705.65 & 23.29 & 150 \\
            1 & 2455622.77780329 &  153.97 & 25.34 & 150 \\
            1 & 2455622.77974752 & -559.16 & 44.49 & 150 \\
            1 & 2455622.78303434 &  220.63 & 45.80 & 150 \\
            1 & 2455622.78497857 &  593.80 & 33.47 & 150 \\
            1 & 2455622.78689970 &   58.16 & 29.43 & 150 \\
        \enddata
    \tablecomments{ We list the first 10 entries to illustrate content; the table is available in its entirety in machine-readable form.}
    
 \end{deluxetable}

\bibliography{revised}

\end{document}